\documentclass{jaa}
\usepackage{natbib}
\usepackage{graphicx}
\usepackage{amsmath}
\usepackage{url}
\usepackage{xcolor}

\usepackage[colorlinks=true,citecolor=blue,linkcolor=blue,urlcolor=blue]{hyperref}

\usepackage[T1]{fontenc}
\usepackage{ae,aecompl}

\def\aj{AJ}%
\def\actaa{Acta Astron.}
\def\apj{ApJ}
\def\apjl{ApJL}
\def\aap{A\&A}
\def\apss{Ap\&SS}
\def\basi{BASI}
\def\basl{Bull. Soc. R. Sci. Li\'ege}
\def\csci{Curr. Sci.}
\def\ijohos{Indian j. hist. sci.}
\def\joaa{JApA} 
\def\jai{JAI}
\def\mnras{MNRAS}
\def\pspie{Proc. SPIE}
\def\pasp{PASP}

\begin{document}\sloppy

\title{\fontsize{14.5}{16.5}\selectfont\mbox{A decade of near-infrared capability on the 3.6-m Devasthal Optical Telescope:}\\ instrumentation, operational experience, and the road ahead}

\author{Devendra K. Ojha\textsuperscript{1,*}}
\affilOne{\textsuperscript{1}Department of Astronomy and Astrophysics, Tata Institute of Fundamental Research, Mumbai 400005, India.}

\twocolumn[{
\maketitle
\corres{ojha@tifr.res.in}

\begin{abstract}
The first decade of operation of the 3.6-m Devasthal Optical Telescope (DOT) provides an instructive case study of how a national telescope can acquire scientific capability through a long-term programme of indigenous instrument development. This paper traces the development of the Tata Institute of Fundamental Research (TIFR) near-infrared (NIR) programme from single-channel photometry to array imaging and spectroscopy, and its implementation at the DOT through the TIFR Near Infrared Imaging Camera-II (TIRCAM2) and the TIFR--ARIES Near-Infrared Spectrometer (TANSPEC). TIRCAM2 provides 1--3.7~$\mu$m imaging, sub-arcsecond image quality, long-wavelength narrow-band capability, and a 32$\times$32-pixel mode with approximately 10-ms sampling for fast photometry. TANSPEC provides simultaneous optical-to-NIR coverage over approximately 0.55--2.5~$\mu$m, imaging, and medium-resolution spectroscopy at $R\sim2750$. The resulting scientific programme spans star formation, stellar populations and clusters, stellar variability and eruptive phenomena, evolved stars and binaries, circumstellar dust and planetary nebulae, occultation studies, and time-domain astronomy. We also discuss the recent TIRCAM2 cryogenic refurbishment as an example of the importance of maintainability for long-term facility productivity. The paper concludes with experience-based considerations for sustaining the scientific value of the DOT through specialized instrumentation, rapid-response capability, automation, standard interfaces, and effective community access.
\end{abstract}

}]

\doinum{}
\artcitid{}
\volnum{}
\year{}
\pgrange{1--}
\setcounter{page}{1}
\lp{12}

\section{Introduction}

The 3.6-m Devasthal Optical Telescope (DOT), operated by the Aryabhatta Research Institute of Observational Sciences (ARIES), was technically activated in March 2016 and has since become a national optical and near-infrared (NIR) observing facility. The telescope itself is the result of a multi-decade effort involving site characterization, project development, international industrial collaboration, construction and commissioning \citep{Sagar2019,Kumar2018}. Its first decade is therefore an appropriate point at which to ask not only what scientific results have been obtained, but also what combination of instrumentation and operations has made those results possible.

A simple chronological history of the DOT is already available \citep{Sagar2019}. The broader historical development of the Devasthal observatory and the TIFR--ARIES collaboration has also been documented recently by \citet{Sagar2024}. Likewise, the detailed performance of the TIFR Near Infrared Imaging Camera-II (TIRCAM2) and the TIFR--ARIES Near-Infrared Spectrometer (TANSPEC) has been published elsewhere \citep{Baug2018,Sharma2022TANSPEC}. The purpose of this paper is therefore different. It is a technical synthesis centred on a practical question: \emph{what lessons from the first decade of NIR operation can guide the development, maintenance, and use of the DOT during its next decade?}

The experience is also illustrative of a broader transition in ground-based infrared astronomy, in which the scientific value of a facility increasingly depends on the sustained availability of specialized instruments and on the ability to adapt them to changing observing requirements. For a 3--4 m class telescope, such capabilities can provide complementary opportunities for observations requiring flexibility, repeated access, rapid response, or wavelength coverage that is not readily available through larger facilities. The DOT experience therefore offers a case study for considering how instrumentation and observatory operations can evolve together to sustain scientific productivity over a long time scale. An important aspect of this experience is that instrumentation development and telescope operations have evolved together, with lessons from commissioning and scientific use feeding into subsequent instrument designs and observing strategies. This continuity provides a basis for assessing which capabilities are worth maintaining, upgrading, or developing further as the DOT enters its second decade.

Published instrument measurements are preferred wherever a peer-reviewed value is available. The paper also records the recent TIRCAM2 cryogenic refurbishment as an engineering case study. The refurbishment result is presented as an operational diagnostic, not as a substitute for a complete cryogenic performance characterization. This article originated from a presentation delivered at an ARIES meeting on 24 March 2026 to mark ten years of operation of the 3.6-m DOT; the present manuscript is an independent technical synthesis prepared for the wider astronomical community.

The paper is organized as follows. Section~2 outlines the development of the TIFR NIR instrumentation programme leading to the DOT capabilities, and Section~3 describes the principal NIR instruments at the DOT. Sections~4--7 discuss the scientific return, operational experience, future NIR instrumentation, and the forward roadmap, while Section~8 presents the main conclusions.

\section{Evolution of the TIFR Near-Infrared Instrumentation Programme}

The TIFR ground-based infrared programme began with single-element infrared detectors and subsequently evolved toward array-based cameras and spectrographs. The broader TIFR star-formation programme was summarized by Ghosh (2005), while a later historical account traces the instrumentation progression from single-element detectors to larger-format focal-plane arrays and subsequent imaging and spectroscopic systems \citep{Ghosh2005,Ghosh2022}. During the 1980s and early 1990s, single-channel PbS and InSb photometers were used for JHK observations on Indian 1-m-class telescopes. The published record includes NIR observations of variable stars and RS~CVn systems, JHK photometry of previously unidentified infrared sources, studies of the 2.7-$\mu$m water-vapour absorption in Miras, and investigations of infrared excess in HZ~Herculis and Be stars \citep{Verma1982,Verma1983a,Verma1983b,Verma1983c,Ghosh1984,Iyengar1983a,Iyengar1983b,Iyengar1989,GhoshHZ1989,Apparao1993}. The early instrumentation work also included the development of data-acquisition electronics for the TIFR NIR camera programme \citep{GhoshNaik1993}. The programme therefore accumulated experience in detector operation, cryogenic handling, calibration, and NIR observing under Indian conditions before the introduction of imaging arrays.

The transition to imaging began with the TIFR Near Infrared Imaging Camera-I (TIRCAM1), a 58$\times$62-pixel InSb array camera developed for the 1.2-m Mount Abu telescope. Its first-light observations established JHK imaging and demonstrated the feasibility of narrow-band observations near 3.9~$\mu$m \citep{Ojha2002}, while subsequent observations explored the L$^{\prime}$-band performance of the camera \citep{Ojha2003}. The camera was also used in NIR monitoring of the eruptive young star V1647 Ori, as part of a broader multi-instrument campaign \citep{Ojha2006}. These results demonstrated that the transition from single-channel photometry to array imaging was accompanied by a corresponding expansion in the scientific use of the facility.

TIRCAM1 was subsequently upgraded to TIRCAM2, using a 512$\times$512 InSb Aladdin III array and redesigned optics for 2-m-class telescopes \citep{Naik2012}. TIRCAM2 was initially commissioned and used with the 2-m Inter-University Centre for Astronomy and Astrophysics Girawali Observatory telescope, where its observing capabilities and performance were characterized \citep{Naik2012}. The camera was subsequently adapted to the DOT, where it became the first TIFR NIR imaging capability on the new 3.6-m facility \citep{Baug2018}. This history matters because the DOT did not create the NIR capability from zero; it provided a much larger aperture on which a pre-existing instrumentation programme could mature.

A parallel spectroscopic pathway developed through the TIFR Near Infrared Spectrometer and Imager (TIRSPEC), an imaging spectrograph and imager for the 2-m Himalayan Chandra Telescope (HCT) \citep{Ninan2014}. TIRSPEC provided experience with cryogenic NIR spectroscopy, detector operation, instrument software and community use. That experience, together with the TIRCAM2 programme, contributed to the development of TANSPEC for the larger DOT.  Alongside the DOT-focused NIR developments described above, the broader TIFR instrumentation programme has also included the development of the Multi-Object Infrared Spectrograph (MOIS), a configurable-slit multi-object spectrograph. The MOIS concept and optical design were described by \citet{Surya2023}, while the design and laboratory testing of a cryogenic configurable-slit unit prototype were reported by \citet{Madhwani2023}. This parallel development reflects the breadth of TIFR's efforts in advancing indigenous infrared instrumentation.

The TIFR--ARIES Multi-Object Optical to Near-Infrared Spectrograph (TA-MOONS) represents a major ongoing instrumentation effort for the DOT. Its optical, mechanical and front-end designs have been developed through a series of studies and instrument-development activities \citep{Poojary2024,Shah2024}, providing a planned next-generation multiplexed spectroscopic capability for the facility.

\begin{figure*}[t]
\centering
\includegraphics[width=0.78\textwidth]{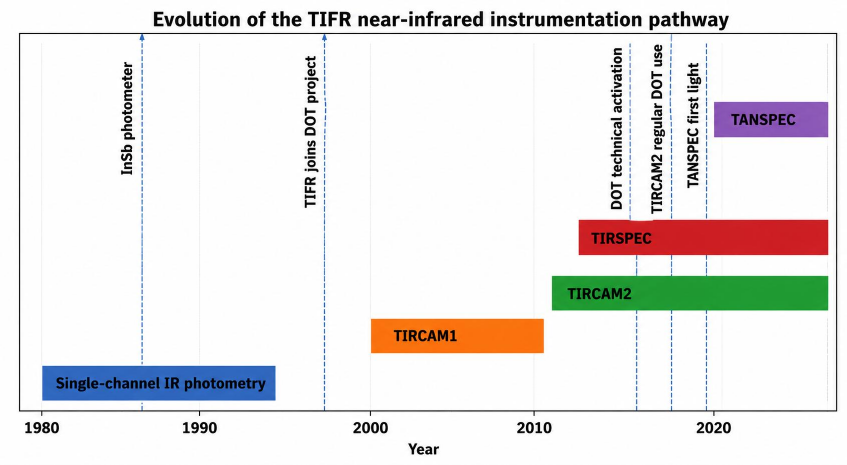}
\caption{Development pathway of the TIFR NIR instrumentation programme leading to the DOT capabilities. The figure is an original synthesis of the instrument history and published technical literature; it is not a reproduction of a figure from an earlier publication.}
\label{fig:timeline}
\end{figure*}

Figure~\ref{fig:timeline} summarizes this pathway. The important progression is from detector familiarity, to array imaging, to sustained cryogenic operation, and finally to broad-band spectroscopy and multiplexed instrumentation.

\section{TIRCAM2 and TANSPEC: Complementary Near-Infrared Capabilities of the DOT}
The DOT instrumentation architecture allows the telescope to combine main-port and side-port capabilities. TIRCAM2 was moved from the main port to a side port in 2019, while TANSPEC is a main-port instrument. This distinction became scientifically important because a side-port instrument can remain available for longer periods and can be used close in time to observations with a main-port instrument \citep{Bhagat2023}.

The principal characteristics of the three instruments relevant to the development pathway are summarized in Table~\ref{tab:instruments}. TIRSPEC is included as a predecessor rather than as a DOT facility instrument.

\begin{table*}[t]
\tabularfont
\caption{Representative characteristics of the NIR instrumentation pathway. Published performance values are used where available.}
\label{tab:instruments}
\begin{tabular}{p{2.0cm}p{2.2cm}p{2.0cm}p{3.0cm}p{4.6cm}}
\topline
Instrument & Detector & Wavelength & Principal mode & Representative capability \\
\midline
TIRCAM2 & 512$\times$512 InSb & 1--3.7~$\mu$m & Imaging; fast sub-array & 86.5$^{\prime\prime}\times$86.5$^{\prime\prime}$ field; JHK and narrow-band imaging; $\sim$10-ms sampling in 32$\times$32 mode \\
TANSPEC & 2048$\times$2048 H2RG & 0.55--2.5~$\mu$m & Imaging and spectroscopy & $R\sim2750$ cross-dispersed spectroscopy; $R\sim100$--350 prism mode; $60^{\prime\prime}\times60^{\prime\prime}$ imaging field \\
TIRSPEC$^{a}$ & 1024$\times$1024 HgCdTe & 1--2.5~$\mu$m & Imaging and spectroscopy & $R\sim1200$ spectroscopy on HCT; important NIR spectroscopic predecessor \\
\hline
\end{tabular}
\tablenotes{$^{a}$TIRSPEC is included to show the engineering pathway and is not mounted on the DOT.}
\end{table*}

\subsection{TIRCAM2: imaging beyond the conventional NIR bands}
TIRCAM2 uses a closed-cycle helium cryocooler and a 512$\times$512 InSb Aladdin III detector. On the DOT, the camera provides an approximately 86.5$^{\prime\prime}\times$86.5$^{\prime\prime}$ field with a 0.169$^{\prime\prime}$ pixel scale and an effective wavelength range of about 1--3.7~$\mu$m, limited by the camera optics \citep{Baug2018}. Its filter set includes J, H, K, Br$\gamma$, K-continuum, a 3.28-$\mu$m polycyclic aromatic hydrocarbon (PAH) filter and a narrow-L filter centred near 3.59~$\mu$m.

The 2017 characterization established sub-arcsecond NIR image quality at Devasthal. The best reported K-band image had an FWHM of approximately 0.45$^{\prime\prime}$, with generally sub-arcsecond image quality during the calibration observations \citep{Baug2018}. This is an important facility result because the performance of NIR imaging depends on the combined behaviour of the atmosphere, telescope, detector sampling and thermal background, rather than on detector sensitivity alone. \citet{Baug2018} reported limiting magnitudes of approximately J=19.0, H=18.8 and K=18.0 for the specified observations, together with detection of sources up to WISE W1 $\sim$9.2 mag in the narrow-L band. 

The long-wavelength capability is particularly important for bright dusty sources and PAH-rich environments, where targeted ground-based observations can complement broad-band survey data. The combination of conventional JHK imaging with access to the 3--4~$\mu$m region gives TIRCAM2 a role that is not simply an extension of optical imaging to longer wavelengths.

\subsection{Fast sub-array photometry}
The most consequential later modification to TIRCAM2 was not a new detector but a change in readout architecture. For lunar-occultation work, the full 512$\times$512 array was too slow; a 32$\times$32 sub-array was therefore implemented through modifications to the computer software and controller digital signal processor (DSP). The resulting sampling interval is approximately 10~ms, with a total exposure time of about 4.9~ms and an inter-frame interval of about 9.8~ms in the standard central capture configuration \citep{Sharma2022LO,Naik2023}.

This capability converted TIRCAM2 into a genuine time-domain instrument. The published lunar-occultation programme demonstrated that the mode could record diffraction patterns and support measurements of stellar angular diameters and close binaries. The same capability is applicable to other rapid phenomena when the source is bright enough.

\subsection{The side-port interface as a scientific upgrade}
The move of TIRCAM2 to a DOT side port in 2019 is an example of an operational modification with a direct scientific consequence. The side-port arrangement permits longer operating periods and near-simultaneous observations with a main-port instrument \citep{Bhagat2023}. In practical terms, this reduces the dependence of fast or opportunistic observations on the main-port instrument schedule.

The broader lesson is that telescope productivity should include interface architecture as a performance parameter. A mature detector that is available when an occultation or transient occurs can have greater scientific value than a technically superior detector that is available only after a lengthy installation sequence.

\subsection{TANSPEC: optical-to-NIR spectroscopy in a single exposure}
TANSPEC was commissioned on the DOT in 2019 and made available for science observations from October 2020 \citep{Sharma2022TANSPEC}. It employs a 2048$\times$2048 H2RG detector and provides approximately 0.55--2.5~$\mu$m coverage. Its modes include imaging, cross-dispersed spectroscopy at $R\sim2750$, and lower-resolution prism spectroscopy at approximately $R\sim100$--350. The imaging field is about $60^{\prime\prime}\times60^{\prime\prime}$.

The most important feature is the continuous optical-to-NIR spectral coverage in a single exposure. This is particularly relevant for young and embedded objects, for which optical extinction, accretion signatures, emission lines and NIR continuum properties can be studied within one instrumental framework. The published commissioning paper reports imaging sensitivities, for the stated assumptions, of J=20.5, H=19.5 and K$_s$=18.3 mag for a one-hour exposure at a signal-to-noise ratio (S/N) of 10, together with lower-resolution and cross-dispersed spectroscopic sensitivities \citep{Sharma2022TANSPEC}. 

\begin{figure}[t]
\centering
\includegraphics[width=0.98\columnwidth]{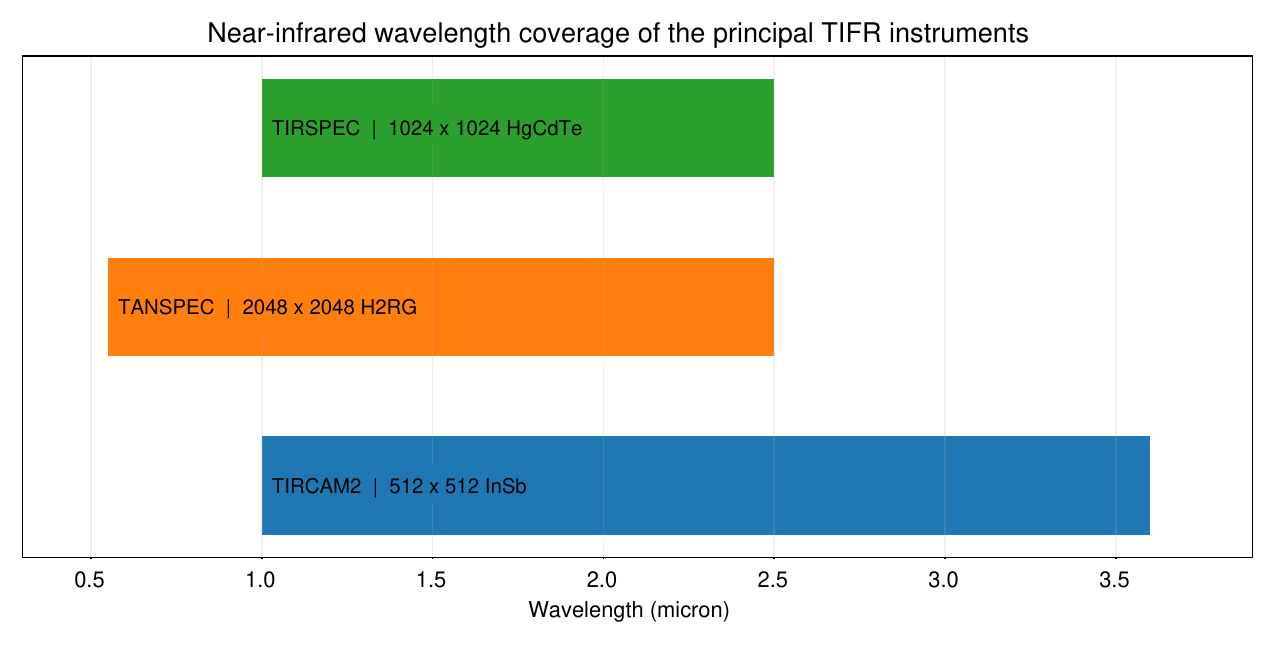}
\caption{Approximate wavelength domains of TIRCAM2, TANSPEC and the predecessor TIRSPEC. TIRCAM2 extends imaging into the 3--4~$\mu$m region, whereas TANSPEC provides continuous optical-to-NIR coverage with imaging and spectroscopy.}
\label{fig:wavelength}
\end{figure}

Figure~\ref{fig:wavelength} illustrates the complementary wavelength domains of the three principal generations of TIFR NIR instruments.

\section{Scientific return enabled by the instrumentation}
A national instrument programme should ultimately be evaluated by the measurements it enables. The published record demonstrates sustained use of both TIRCAM2 and TANSPEC, but publication counts alone are not a reliable measure of scientific impact. A more informative assessment is to identify the capabilities that enabled measurements that would otherwise have been difficult or unavailable.

\begin{figure*}[t]
\centering
\includegraphics[width=0.88\textwidth]{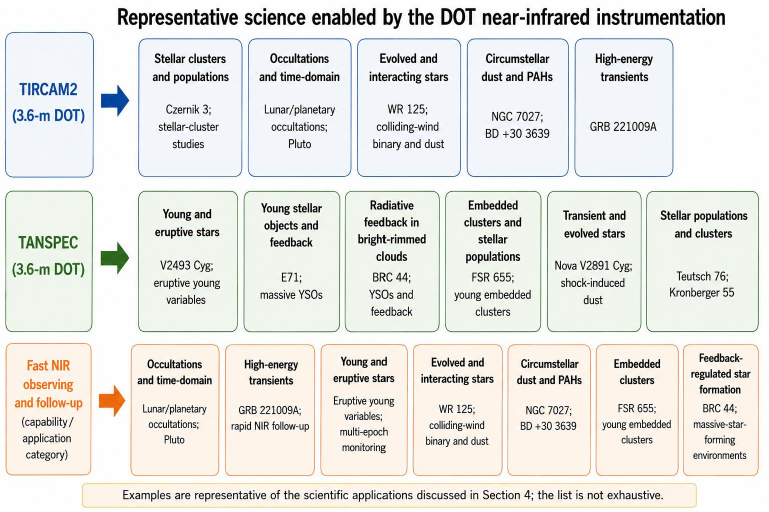}
\caption{Representative science applications enabled by the NIR
instrumentation programme at the 3.6-m DOT.
The examples span stellar populations, young and eruptive stars, occultations,
evolved and interacting stars, circumstellar dust and PAHs, high-energy
transients, and star formation. The examples are representative of the
scientific applications discussed in Section~4 and are not exhaustive.}
\label{fig:science}
\end{figure*}

The examples below, summarized in Fig.~\ref{fig:science}, are grouped by their principal science drivers to make the links between instrumental capabilities and scientific applications more explicit.

\subsection*{Star formation, accretion and feedback}
TANSPEC's simultaneous optical-to-NIR coverage has supported spectroscopic studies of eruptive young stars and their accretion and outflow properties \citep{Ghosh2023TANSPEC}. Long-term spectro-photometric monitoring of the FU Ori-type object V2493~Cyg also incorporated TANSPEC observations from the DOT, demonstrating the value of combining optical and NIR spectroscopy over extended time baselines \citep{Ghosh2023V2493}. More recently, TANSPEC observations formed part of a decade-long investigation of the eruptive young star V1180~Cas, revealing coupled variability associated with accretion, circumstellar extinction, and outflow activity \citep{Chand2026V1180}. TANSPEC spectroscopy has also been used to investigate young stellar objects and radiative feedback in the bright-rimmed cloud BRC~44 \citep{Rishi2025BRC44}, and to study the role of massive-star feedback and ongoing accretion in the Galactic MIR bubble [HKS2019]~E71 \citep{Verma2025E71}. TANSPEC observations of the young cluster Kronberger~55 and its surrounding environment have been used to identify young stellar objects and investigate the associated molecular structure \citep{Verma2023K55}.

\subsection*{Stellar populations and cluster environments}
Deep JHK observations of the open cluster Czernik~3 with TIRCAM2, combined with Gaia and Pan-STARRS data, were used to investigate its structure, membership, mass function, and dynamical state \citep{Sharma2020Cz3}. TANSPEC observations of Teutsch~76, also combined with Gaia and Pan-STARRS data, were used to examine its stellar population, structural parameters, and dynamical state \citep{Sharma2023T76}. Deep TANSPEC imaging of the embedded cluster FSR~655 provided a detailed characterization of its stellar population, mass distribution, and ongoing star-formation activity \citep{Rawat2024FSR655}. Together, these studies demonstrate the contribution of DOT NIR imaging and spectroscopy to the characterization of open and embedded stellar clusters.

\subsection*{Circumstellar and evolved stellar environments}
TIRCAM2 has been used for long-term NIR monitoring of the colliding-wind binary WR~125, revealing changes in its K-band emission associated with an episode of dust formation \citep{Arora2021}. At longer wavelengths, observations of the planetary nebulae NGC~7027 and BD~+30$^\circ$~3639 demonstrated the use of the 3.28-$\mu$m PAH and narrow-L bands for spatially resolved studies of circumstellar emission \citep{Anand2020}. These applications illustrate how access to the 3--4~$\mu$m region can support studies of dusty circumstellar environments and evolved stellar systems.

\subsection*{Time-domain observations and transient phenomena}
The fast-readout capability of TIRCAM2 has enabled lunar and planetary occultation observations. Observations at the DOT have contributed to measurements of stellar angular diameters and close binary systems \citep{Richichi2020,Sharma2022LO}. The Pluto occultation observed on 6 June 2020 provides a particularly clear planetary application: the event was recorded in the H band with TIRCAM2 on the 3.6-m DOT and contributed to the determination of Pluto's atmospheric pressure \citep{Sicardy2021}. TANSPEC observations have also contributed to the multi-epoch investigation of Nova V2891~Cygni and its shock-induced dust formation \citep{Kumar2022Nova}. In addition, NIR observations of GRB~221009A with TIRCAM2 contributed to multiwavelength investigations of this exceptionally energetic transient and its possible associated supernova component \citep{Ror2024}. These observations demonstrate the role of specialized observing modes and flexible access in studies of occultations and transient events.

The scientific return also includes the development of observing and data-reduction tools. For TANSPEC, the PYTANSPEC package provides a dedicated route from raw two-dimensional data to extracted spectra \citep{GhoshPYTANSPEC}. A recent upgrade extends the reduction framework to all available TANSPEC slit widths and both low-resolution and cross-dispersed modes, with improved wavelength and flux calibration, while the associated HxRGproc package provides enhanced detector cleaning and non-linearity correction \citep{Reji2026}. Such software is integral to the observing capability and to the practical accessibility of the instruments.

\section{Operational experience: maintainability and scientific availability}
Commissioning is only the beginning of the life of a cryogenic astronomical
instrument. Over a decade, detector ageing, compressors, cold heads, vacuum
systems, electronics, software, telescope interfaces and observing procedures
become as important as the original optical design. The TIRCAM2 experience
provides a concrete example.

\subsection{TIRCAM2 cryogenic refurbishment in 2024--2026}

In November 2024, contamination was found in the helium gas lines, compressor
and CTI cold head, and TIRCAM2 was shut down. Servicing in January 2025
improved the system but the camera reached only about 150 K. A subsequent test
in July 2025, including compressor testing with a third-party cryopump and
overhaul of the cold head, restored operation near 35 K, but the measured
heater-power operating point was only about 13\%, compared with more than 18\%
in earlier operating records. The system did not provide sufficiently stable
operation at the desired 35-K condition for long-duration observations.

The camera was returned to TIFR in December 2025 for cold-head replacement.
Following installation of a new CTI cold head, tests on 16 March 2026 showed
operation at the target temperature with a heater-power operating point of
about 20\%, compared with about 14\% for the previous cold head under the
corresponding test condition. The increase in the heater-power operating point
is an important engineering indication of the improved cryogenic operating
condition of the system. In particular, maintaining a stable heater-power
margin at the target temperature is important for reliable operation of a
cryogenic detector system, as it provides operational headroom against
variations in thermal load and other environmental or instrumental
conditions.

The refurbishment therefore provides an example of lifecycle
engineering in a mature astronomical instrument. Rather than replacing the
camera, identification and replacement of a critical cryogenic subsystem
allowed the existing detector system to be brought back to a more stable
operating regime. The experience emphasizes the value of retaining
diagnostic expertise, access to critical components, and the capability to
refurbish critical subsystems and prolong instrument life.

Table~\ref{tab:tircamstatus} records the operational sequence. The episode
demonstrates why lifecycle engineering should be included in the practical
assessment of telescope performance. A national facility benefits when
critical components, spares, diagnostic procedures and institutional expertise
are retained long enough to refurbish instruments rather than replacing them
prematurely.

\begin{table}[!b]

\tabularfont

\caption{TIRCAM2 cryogenic-operational sequence reconstructed from maintenance
and test records available to the author.}

\label{tab:tircamstatus}

\setlength{\tabcolsep}{2pt}

\begin{tabular}{p{1.25cm}p{5.0cm}}

\topline

Date & Operational result \\

\midline

Nov. 2024 & Helium path and cold head contaminated; instrument shut down. \\

Jan. 2025 & Servicing restored cooling only to about 150 K. \\

Jul. 2025 & About 35 K reached, but heater power was about 13\%; long-duration stability remained inadequate. \\

Dec. 2025 & TIRCAM2 returned to TIFR; cold-head replacement undertaken. \\

16 Mar. 2026 & New cold head: about 20\% heater power at target temperature, versus about 14\% for the previous head. \\

\hline

\end{tabular}

\tablenotes{The heater-power values are engineering diagnostics obtained under
the corresponding test conditions and are not intended as a measure of
astronomical performance.}

\end{table}

\subsection{Instrument interfaces and changeover time}

The side-port transformation of TIRCAM2 suggests a second operational metric:
instrument availability. If a fast camera is mounted only when a particular
proposal is scheduled, its response to an unexpected occultation or transient
is limited. A side-port instrument can instead be treated as a persistent
facility resource.

An important next step for the facility would be to quantify instrument-change
time rather than treating it only as an operational detail. If routine changes
can be completed during daytime periods, loss of nighttime observing can be
minimized. A facility dashboard could therefore record changeover time,
cryogenic recovery time, fraction of scheduled hours delivered, downtime by
subsystem, and the fraction of observations completed without engineering
intervention. Such metrics would provide an objective basis for prioritizing
engineering effort.

\subsection{Environmental conditions and maintenance}

Devasthal is not an extremely dry high-altitude site. Humidity, dust and
thermal background therefore require continuous attention. These factors are
not arguments against the site; rather, they define engineering requirements
for mirror maintenance, instrument storage and environmental control.

Environmental maintenance should similarly be treated quantitatively. Regular
monitoring of dust deposition, mirror reflectivity, image quality and
background levels would allow maintenance intervals and cleaning procedures
to be optimized from measured facility performance rather than from fixed
schedules alone.

The first decade of DOT NIR observations provides a sound basis for assessing instrument performance. However, the available records have not yet been compiled uniformly over the full period, so reliable uptime fractions or typical changeover times cannot yet be estimated.


The maintenance sequence in Table~\ref{tab:tircamstatus} records a specific TIRCAM2 cryogenic-maintenance episode, not the overall observing availability of the camera or the DOT NIR facility. A systematic record of scheduled and delivered science hours, downtime, instrument-change and cryogenic-recovery times, and the causes of lost observing time would support a fuller assessment and help identify improvements in observing efficiency.

\section{TA-MOONS: towards multiplexed spectroscopy}

The TIFR--ARIES Multi-Object Optical to Near-Infrared Spectrograph (TA-MOONS)
is being developed as a deployable multi-object spectrograph for the DOT. The
published design work describes approximately 0.36--2.50~$\mu$m wavelength
coverage, medium spectral resolution near $R\sim2700$, eight simultaneously
accessible sources within a 12-arcmin field, and mirror-based deployable
pickup arms \citep{Poojary2024,Shah2024}. The principal science motivation
includes spectroscopic surveys of young stellar objects, with other proposed
applications spanning star clusters, galaxy groups, exoplanet transmission
spectroscopy, protostellar accretion and outflows, and emission-line studies.
These should be regarded as science drivers and design requirements rather
than as demonstrated performance.

The current published design papers provide the appropriate basis for
assessing the instrument at this stage. Final on-sky performance, reliability,
commissioning time, and observing efficiency should be assessed after
integration and commissioning rather than inferred from the design
specifications.

The scientific importance of TA-MOONS extends beyond multiplexing. It is also
a technology-development programme linking current DOT instrumentation to
requirements relevant to future large-aperture optical/infrared facilities.
Deployable optics, precision stages, cryogenic integration, and broad-band
calibration are among the technical areas that can provide relevant experience
for the next generation of national instruments.

\begin{figure*}[t]

\centering

\includegraphics[width=0.84\textwidth]{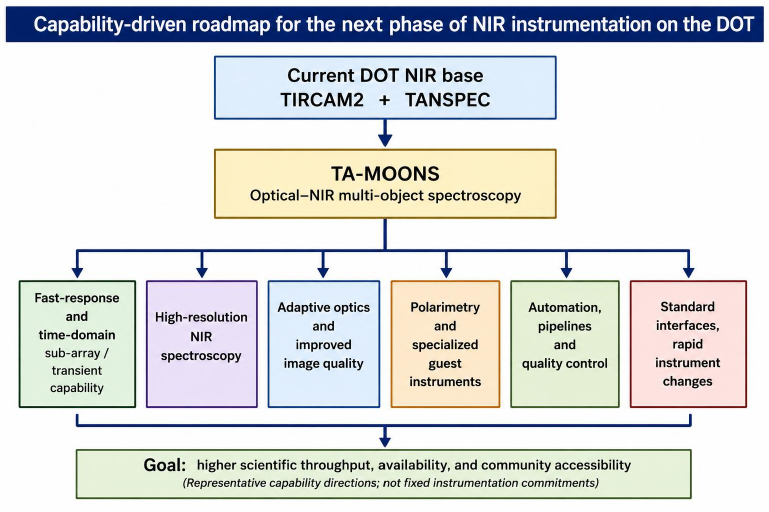}

\caption{Capability-driven roadmap for the next phase of NIR instrumentation
on the DOT. TA-MOONS represents the principal current development towards NIR
multiplexed spectroscopy, while fast observing, high-resolution NIR
spectroscopy, adaptive optics, polarimetry, automation, standardized
interfaces, and guest instruments provide complementary possibilities. The
roadmap is an original synthesis of facility-level priorities discussed in
this article and is not intended to imply fixed future instrumentation
commitments.}

\label{fig:roadmap}

\end{figure*}

TA-MOONS could provide an increase in spectroscopic multiplexing and
survey efficiency without changing the telescope aperture. Its eventual
scientific value will depend not only on the optical and mechanical performance
of the instrument, but also on target-acquisition reliability, calibration
stability, observing software, data-reduction capability, and the time required
to configure the instrument between programmes. The roadmap in
Figure~\ref{fig:roadmap} summarizes the complementary capabilities and possible directions for the next phase of NIR instrumentation on the DOT.

\section{Forward Roadmap for the Next Decade}

The first decade of DOT operations provides several lessons that may inform
future development of the facility. The following points
are therefore offered as experience-based considerations rather than as
prescriptive recommendations.

The next decade could be planned around capabilities that complement rather
than duplicate those of much larger facilities. For the DOT, distinctive strengths include rapid access, flexible scheduling, a stable instrument
suite, predictable performance, and the ability to obtain repeated observations
for time-domain and monitoring programmes. The aim need not be to compete with
larger telescopes in aperture, but rather to maximize the scientific return
that can be obtained reliably from a 3.6-m facility.

Based on these experiences, six areas warrant consideration
when planning for the next decade.

\begin{enumerate}

\item \textbf{Measure and reduce downtime.} Instrument-change time, cryogenic
recovery, preventive maintenance and delivered observing hours could be
monitored as quantitative facility metrics.

\item \textbf{Preserve fast-response capability.} TIRCAM2's sub-array mode
demonstrates that modest changes in readout architecture can create a
distinctive science capability. Maintaining such capability as an
operationally accessible mode could preserve access for time-domain observations.

\item \textbf{Support the multiplexing transition.} As TA-MOONS progresses
towards science operations, mature observing software, calibration tools and
data-reduction pipelines will be important components of the overall observing
capability.

\item \textbf{Standardize interfaces.} Common mechanical, electrical,
software and data interfaces can reduce the recurring effort involved in
integrating instruments and transferring operational knowledge.

\item \textbf{Treat community access as part of instrument design.}
Documentation, proposal tools, exposure-time calculators, automated quality
control and predictable scheduling can strongly influence how much science a
technically capable instrument actually delivers.

\item \textbf{Develop future capabilities through science cases.}
High-resolution NIR spectroscopy, adaptive optics, polarimetry and
guest-instrument programmes could be considered where they address
well-defined scientific gaps or provide pathfinder technologies for
future large-aperture facilities.

\end{enumerate}

The DOT can play a complementary role in the Indian and international observing ecosystem. In geometric terms, a 3.6-m telescope has about 3.2 times the collecting area of a 2-m telescope, before accounting for central obstruction and throughput. Actual sensitivity also depends on instrument efficiency, detector performance, sky background and observing conditions. The DOT's established NIR imaging and optical-to-NIR spectroscopy complement 2-m-class facilities, while larger telescopes offer greater collecting area for programmes that require it. A quantitative comparison of scientific output is not attempted because comparable data for a common period are not available.

\section{Conclusions}
The first decade of the 3.6-m DOT demonstrates the scientific value of coupling a national telescope to a coherent programme of indigenous instrument development. The TIFR NIR pathway has converted accumulated detector, cryogenic, software and observing expertise into repeatedly usable capabilities through TIRCAM2 and TANSPEC. These instruments have supported a diverse scientific programme spanning star formation, stellar populations and clusters, stellar variability and eruptive phenomena, evolved stars and binaries, circumstellar dust, occultations and transient astronomy.

The experience also shows that the long-term performance of an astronomical instrument depends on more than its optics and detector. Maintainability, reliable interfaces, observing software, calibration and data-reduction tools, documentation and user support all contribute to scientific productivity. The TIRCAM2 refurbishment highlights the importance of retaining the expertise and infrastructure needed to repair mature instruments. Its side-port availability and fast-readout mode also show how operational flexibility can support distinctive observing programmes.

The next decade should build on this foundation by sustaining existing capabilities, monitoring operational performance systematically and developing additional instrumentation in response to well-defined science requirements. A reliable, instrument-rich and accessible 3--4-m national telescope can remain scientifically important by providing complementary opportunities alongside both 2-m-class facilities and larger-aperture observatories.

\balance
\section*{Acknowledgements}
The author sincerely thanks the anonymous referee for constructive comments and suggestions, which have helped improve the clarity and presentation of this paper.
We gratefully acknowledge the scientists, engineers, technical staff, students
and observatory personnel, past and present, who have contributed to the
development, commissioning, operation and scientific use of the TIFR
near-infrared instrumentation over several decades. We sincerely thank our
present and past colleagues at TIFR and ARIES for their scientific, technical
and administrative support throughout these programmes, and the
staff of the 3.6-m Devasthal Optical Telescope for their continued support.
We also gratefully acknowledge the Directors of TIFR and ARIES, past and
present, for their continued encouragement and institutional support of these
instrumentation and observing programmes. We acknowledge the MKIR team and
the wider astronomical community for their contributions to and scientific use
of these facilities. We gratefully acknowledge the support of the Department
of Science and Technology and the Department of Atomic Energy, Government of
India. D.K.O. acknowledges support from the Department
of Atomic Energy, Government of India, under Project Identification No. RTI 4012.

\section*{Data Availability Statement}
The published instrument performance values in this article are available from the cited literature. The TIRCAM2 refurbishment values are derived from instrument maintenance and test records available to the author. No new astronomical science dataset is introduced. 

\section*{Conflict of Interest}
The author declares no conflict of interest related to this manuscript.

\end{document}